\documentclass[sigconf,nonacm]{acmart}

\setcopyright{none}
\renewcommand\footnotetextcopyrightpermission[1]{}

\AtBeginDocument{%
  \fancypagestyle{firstpagestyle}{%
    \fancyhf{}%
    \fancyfoot[C]{\thepage}}%
  \fancypagestyle{standardpagestyle}{%
    \fancyhf{}%
    \fancyfoot[C]{\thepage}}%
}
\AtBeginDocument{%
  }

\begin{document}

\title{Sipping Wine in VR: Enhancing Immersed Product Testing Research with Mixed Reality Interactions}

\author{Imogen Barker}
\affiliation{%
  \institution{School of Biosciences, University of Nottingham}
  \city{Nottingham}
  \country{United Kingdom}
}

\author{Martin Flintham}
\correspondingauthor
\email{martin.flintham@nottingham.ac.uk}
\orcid{0000-0003-4717-3825}
\affiliation{%
  \institution{School of Computer Science, University of Nottingham}
  \city{Nottingham}
  \country{United Kingdom}
}

\author{Rebecca Ford}
\email{r.ford@nottingham.ac.uk}
\affiliation{%
  \institution{School of Biosciences, University of Nottingham}
  \city{Nottingham}
  \country{United Kingdom}
}

\author{Qian Yang}
\email{qian.yang@nottingham.ac.uk}
\affiliation{%
  \institution{School of Biosciences, University of Nottingham}
  \city{Nottingham}
  \country{United Kingdom}
}


\begin{abstract}
Immersive product testing studies digitally recreate relevant physical environments to understand contextual effects on product experiences. However, they often break immersion by requiring participants to transition out of the virtual environment to allow product interactions and data collection. Immersive methods that combine physical product interactions with data collection are required to minimise these transitions. Moreover, conducting product testing requires facilitation by the researcher running the study, which is problematised by the immersion of the participant. We present a platform that integrates augmented virtuality through passthrough, enabling users to interact with physical objects within virtual environments. This is complemented by custom glassware, which further affords natural wine-drinking behaviours while wearing Head-Mounted Displays. Users completed a semi-self-facilitated study journey through various virtual environments, providing real-time responses via embodied interactions with virtual questionnaire interfaces. We present findings from a qualitative study using this approach to trial wine consumption in virtual contexts. We present lessons for integrating mixed-reality interactions into product testing studies, combining physical consumables with virtual content and introducing in-situ data collection to reduce disruptive transitions. 
\end{abstract}


\begin{teaserfigure}
 \includegraphics[width=\textwidth]{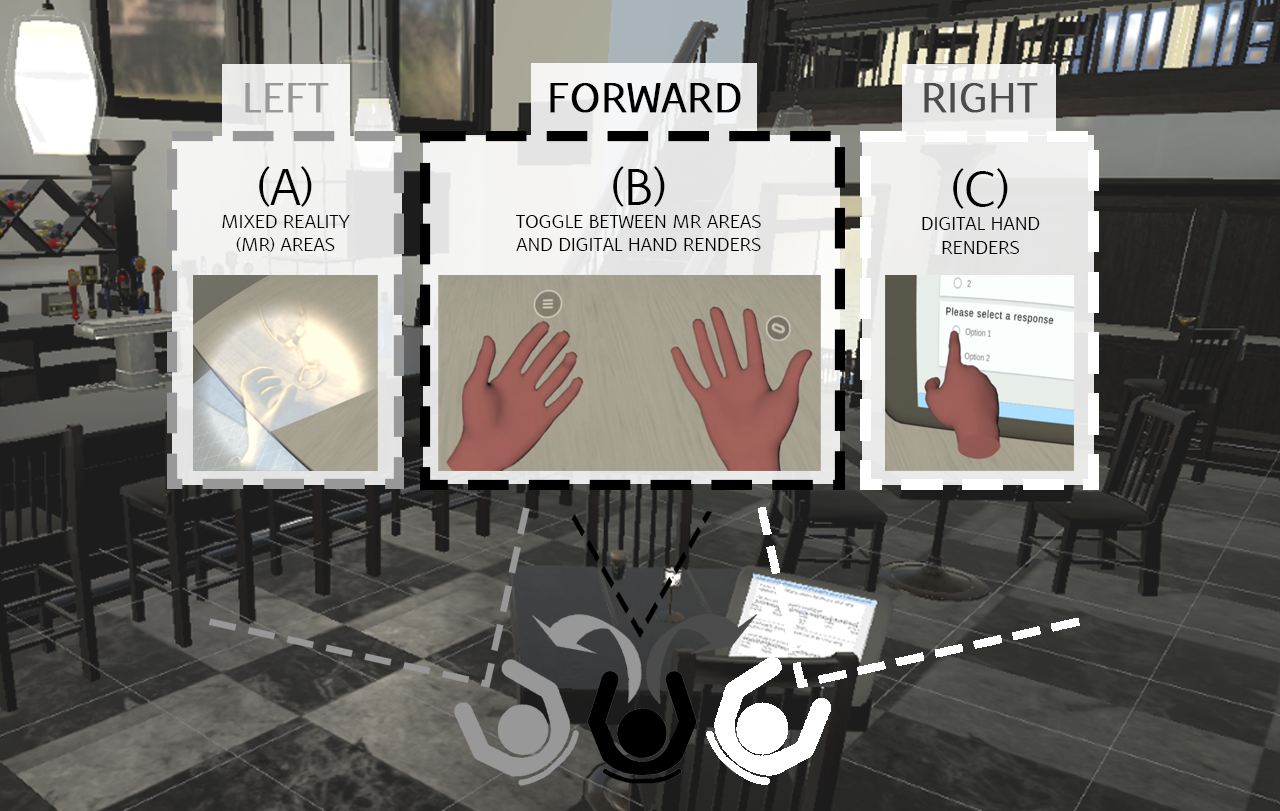}
  \caption{A diagram showing the transition between the Mixed Reality feature in the virtual bar scene, allowing users to see their real hands (A) to virtual hands responsive to hand movements (C) achieved by crossing an invisible toggle threshold (B).}
  \Description{A diagram showing the transition between the Mixed Reality feature in the virtual bar scene, allowing users to see their real hands (A) to virtual hands responsive to hand movements (C) achieved by crossing an invisible toggle threshold (B).}
  \label{fig:teaser}
\end{teaserfigure}


\maketitle

\section{Introduction}
The rise and continued development of immersive technologies has broadened their scope and accessibility, offering new research opportunities in a variety of disciplines. As the lines between the physical and digital worlds increasingly blur, our connections with brands, products and shared experiences are set to evolve. While some application domains, such as tourism, create virtual encounters with intangible experiences \cite{flavian2019integrating}, retail is exploring direct interactions with physical items \cite{orus2021enhancing}, allowing consumers to engage with prototypes \cite{pizzolante2024virtual} and evaluate products in relevant, dynamically adjustable multi-sensory virtual environments \cite{hoyer2020transforming}. Immersive methodologies can investigate consumer perceptions, behaviours and preferences, providing valuable insights and aiding effective product development \cite{schoniger2021role}. Achieving authentic interactions while retaining experimental control over external variables in virtual experiences has been a persistent challenge. However, Mixed Reality (MR) strategies offer promising alternatives. 

Human-computer interaction (HCI) research has explored how immersive technologies can support or influence human-food interactions (HFI) for developing novel food experiences \cite{obrist2024grand}, \cite{velasco2023future}. Food interactions occur regularly, can be complex, and may last for extended periods \cite{khot2019human}. Virtual reality (VR) and MR are increasingly utilised for such interactions, from eating sushi on the beach \cite{van2021sushi} to chocolate in the countryside \cite{crofton2021exploring}, as they enhance believability and authenticity in virtual product selection and evaluation tasks \cite{bhavadharini2023virtual}. Consuming products in VR, however, presents challenges. Previous beverage research has been hindered by the collision of conventional glassware with head-mounted displays (HMDs), alongside the risk of breakages and spillages, necessitating bespoke solutions \cite{korsgaard2017immersive} \cite{torrico2020effects}. Currently, the most efficient and user-friendly method for integrating cross-reality interactions is to incorporate live footage from external cameras on HMDs through passthrough \cite{liu2024beyond}. Pure mixed reality (PMR) refers to the merging of virtuality and reality, allowing digital and real components to interact across different realms \cite{long2023development}. It is essential to establish seamless two-way interactions between these realities to effectively integrate real and virtual elements in a coherent and immersive manner \cite{yang2022improving}. An approach is needed to facilitate frequent transitions and simultaneous interactions between real products and virtual elements. Extended reality (XR) headsets, such as the Apple Vision Pro and Meta Quest Pro, incorporate video passthrough and inbuilt hand-tracking capabilities that support more intuitive and natural interactions than previous controller setups \cite{cipresso2018past}. These capabilities enable experiences to incorporate complex combinations of interactions with both digital and physical artefacts (e.g., food, furniture and interfaces) alongside the sensory modalities of eating; sight, sound, taste, smell and touch.

Gathering questionnaire data while users are immersed is also challenging. Introducing controllers diminishes the authenticity of the experience and necessitates a learning curve for users. Hand gestures are more intuitive, but some can be harder to implement, e.g. virtual menu access via pinch gestures \cite{garcia2024garden}. Either way, it can evoke frustration when buttons fail to operate smoothly and as anticipated. Users also often notice inaccuracies in virtual environment (VE) details, emphasising the need to align experiences as closely as possible with expectations to ensure high believability \cite{korsgaard2017immersive}. Consequently, immersive technologies for food studies present new practical, facilitation, and design challenges that must be addressed to unlock their full potential. If overcome, these novel experiences could access new insights. 

In some scenarios, novel experiences also necessitate novel design solutions. For instance, enjoying wine necessitates a wineglass, but its conventional design is incompatible with wearing an HMD. Redesigning the glass’s shape accordingly presents various challenges, such as mitigating the risk of spillages and breakages while enabling immersed users to find, orient, lift and drink from the glass. This paper proposes a novel augmented virtuality (AV) method for immersed wine consumption. Our cross-disciplinary approach utilises immersive technology capabilities to expand sensory and consumer research opportunities. By improving immersive study protocols, we offer a new research tool for immersive studies in limitless contexts, potentially facilitating borderless recruitment, reducing costs and unlocking new insights.

\section{Background}

This research builds on the work of Nijman et al. \cite{nijman2019effect}, exploring the development of immersive study protocols for product testing whilst also expanding the HFI field by building on Obrist's \cite{obrist2023reflection} work designing immersive food experiences.

\subsection{Immersive Experiences}

VR headsets have rapidly evolved, significantly reducing entry-level headset costs. Previously, headsets were expensive investments, requiring continuous tethering to powerful computers during studies. All-in-one, cable-free headsets like the Meta Quest 2 enable freer and more natural movements. As hardware capabilities grow, the quality of sensors, lenses, and graphics improves, enhancing immersive and realistic experiences \cite{yang2023research}.  

\subsubsection{Virtual Interactions}

VR completely blocks the headset wearer’s view of the physical world, immersing them exclusively in the virtual world. When an immersed user sees virtual hands interacting with objects in virtual spaces, it increases their sense of ownership over those virtual hands, leading to a deeper psychological connection with the products they touch \cite{luangrath2022observing}. This ‘vicarious haptic effect’ is particularly pronounced when the immersive experience fully engages the user. Thus, virtual environments should incorporate active and purposeful touch interactions, using virtual or real hands rather than cursors or controllers to maximise consumer involvement and perceived ownership.  

Previous research has investigated using digital product renders, often created through photogrammetry, as virtual product representations \cite{gouton2021validation}. Capturing and blending large stacks of photographs to produce these high-resolution renders requires time and expertise, and their high fidelity can seem inconsistent with surrounding graphics. Adding physical qualities to virtual objects, known as ‘tactile augmentation’, is a cost-effective method for enhancing the realism of virtual object interactions \cite{hoffman1998physically}. By aligning a physical object with its virtual representation, users interact with the physical object’s characteristics while observing its virtual manifestation \cite{banquiero2024color}.  

The need for form-changing graphics presents significant challenges, particularly as products are consumed and disappear. Making product renders morph smoothly and realistically to reflect natural consumption is difficult. Consequently, many researchers using digital artefacts do not change their appearance, generating inconsistencies with reality \cite{man2023impact}. To side-step this inability to see the physical world, users were often required to remove their headsets, repeatedly breaking immersion \cite{chen2020assessing} \cite{torrico2021virtual}. Andersen et al. \cite{andersen2019desires} confirmed this quickly diminishes VR effects, affecting experiential believability \cite{wang2020dash}. 

Alternatively, trackers can be integrated into product packaging, such as beer bottles \cite{nijman2019effect}, \cite{yang2022improving}, to help immersed consumers discern the spatial alignment of physical products within their VE. This solution is perfect for packaging that accommodates discreet trackers and direct consumption. Alternative methods, like drinking through straws, can also be used. For wine, consumption from glassware is expected, aligning with the notion that physical objects interacting with digital systems should be designed to relate to the context, encouraging authentic interactions and making the experience more intuitive and engaging \cite{hornecker2006getting}. To achieve this goal, MR can be utilised to incorporate real-world object visibility into VEs. HMD passthrough footage allows users to interact with physical food items and inherently reveals real-time changes as they are consumed \cite{long2023development}. An early use of this footage involved altering the opacity of virtual planes to transition between viewing real food and virtual surroundings \cite{korsgaard2017immersive}. This relatively basic implementation enabled transitions across the virtuality continuum \cite{milgram1995augmented}. These blended approaches, termed Augmented Virtuality Presence (AVP) experiences, offer experimental control while simulating real-world scenarios, integrating virtual and physical elements to meet specific needs. Usually, the real-world elements are visualised and synchronised into the foreground of the virtual world, drawing user focus to this area. Context-aware game applications increasingly use MR to ground ideas and relationships in authentic, blended digital and physical contexts \cite{bonsignore2012mixed}, \cite{sinlapanuntakul2022understanding}. 

\subsubsection{Interfaces, Trajectories and Transitions}

MR experiences are ‘hybrid ecologies’, where virtual and physical worlds interface \cite{benford2011creating}. Users navigating these realms face key transition points \cite{benford2009interaction}. Upon commencing the immersive experience, the human facilitator relinquishes control of the study to the computer system. The system subsequently facilitates various transitions, including switching the user between observation and action, alongside physical and virtual interactions and exiting the experience. This journey is called an ‘interactional trajectory’, encompassing virtual and physical interactions, transitions and collaborative elements. Interactions follow a trajectory through various interfaces, illustrating a typical pattern in how individuals engage with elements \cite{benford2011creating}. These trajectories can shape social interactions by enabling collaboration or enforcing isolation. Designers create canonical trajectories, where the machinery mediates the journey, showing the ideal paths users are expected to take. User trajectories, however, often deviate from these designed pathways. For instance, users may skip sections or engage with virtual objects in unexpected ways. Trajectory frameworks are useful for identifying sources of confusion and disengagement, helping to create seamless and engaging experiences.

Interfaces come in all sizes, from Augmented Reality (AR) spectacles to full-room CAVE setups \cite{benford2005expected}. Technological sensing capabilities continue to evolve, enabling computer systems to respond autonomously to users through voice and motion detection and physiological sensors. Consequently, numerous opportunities exist to diversify transitions through interfaces, from heart rate levels to dance moves. Interface movements can be expected, sensed and/or desired \cite{benford2005expected}. Expected are natural movements; sensed are measurable movements detected by computers; desired are the actions the application needs to function. Applications should be designed to sense natural movements where possible, allowing the system to operate seamlessly. In MR, misalignment between the movement types can break immersion, confuse users or hinder interactions, prompting the need for design solutions or new approaches. Addressing these challenges requires a combination of analytical precision to understand what can be programmed and measured, alongside creativity to determine how users might intuitively move and engage with hybrid environments.  

\subsection{Immersed Data Collection}

Research often requires users to interact and react virtually as they would in real life. Many researchers break immersion for the convenience of completing questionnaires and conversing in the physical world. This weakens the immersive experience, emphasising the need to maintain immersion for effective data collection [10, 27]. New AI-powered interviewing approaches promise to lower interviewer bias and streamline transcription, but require further refinement \cite{kreuzen2023can}. While embodied virtual agents can enhance social presence, ineffective implementation may lead to user distraction and frustration \cite{schmidt2020intelligent}. This can result in biased, brief responses and unnatural behaviours. Consequently, aligning an agent’s realism to the use case is crucial, alongside enabling flowing conversations and establishing emotional connections. Using AI systems to handle and process response data introduces additional study complexities and considerations. Voice activation and smart speaker technology utilising AI are progressing rapidly \cite{terzopoulos2020voice}, but achieving optimal results requires isolated voices, which considerably limits user throughput. Furthermore, dialects and speech speed can affect transcription accuracy, thereby reducing data reliability and necessitating manual checks \cite{gnanamanickam2021hybrid}. Alongside being costly and technically challenging to implement, these approaches can be resource-intensive, increasing lag and lowering performance on standalone HMDs. Central Location Tests typically use tablet devices as a more universal approach for surveys, product testing and multimedia content interactions because they are accessible, simple to use, familiar and intuitive. Some users may feel uncomfortable speaking out loud and may not provide as structured or detailed responses, compared to written feedback methods. To collect data using conventional online survey tools, web browsers must be integrated into VEs. This requires expertise to ensure compatibility with development platforms (e.g., Unity) and HMDs (e.g., Meta Quest 2). Virtual applications like Immersed1 mirror physical screens to virtual screens and sync with mice and keyboards, but are not widely used \cite{yang2019effect}. Using accessories during immersion can initially feel awkward and may cause motion sickness, but it becomes more comfortable with practice. However, widespread familiarity with touchscreen devices and interactions makes data collection via hand gestures preferable. Alongside personal use, tablet and phone devices are commonly used for both Central Location Tests (CLTs) and Home Use Tests (HUTs). The simplicity of controller-free interactions is more inclusive and well-aligned with real-life consumption scenarios. A well-designed immersive experience must combine psychological, cognitive and technical elements for realism and presence.  

\subsection{Human-Food Interactions (HFI)}

Lifetimes are full of food interactions, making multisensory consumption experiences an integral part of the human condition \cite{velasco2025multisensory}. HFI traverses disciplines to explore “the interconnection between the self and food” \cite{choi2014eat}, studying a range of food interactions. From playful dining and food education experiences \cite{pasumarthy2022gooey} to 3D printing chocolate \cite{khot2017edipulse}, augmenting flavours \cite{narumi2011augmented} and controlling smell perception on virtual spacecraft \cite{loke2024smell}. Immersive technologies are advancing rapidly, but effective food integrations necessitate moving beyond "technological solutionism" \cite{tonkinwise2014save} or relying solely on technology’s evolving capabilities. Consumer interactions with food should be considered when creating effective interventions that extend beyond mere correction \cite{comber2012food}, \cite{grimes2008celebratory}. 

Immersive sensory and consumer studies strive to reflect real scenarios and evoke genuine emotional responses and behaviours \cite{piqueras2014impact}. Physical affordance fidelity describes how effectively a virtual space enables users to interact with objects as they would in real life. Virtual behaviours with objects should align with user expectations and be based on their real-world experiences. Virtual contexts must capture the nuances of real experiences \cite{low2021considering}, including visual scene details \cite{gouton2021validation}, spatial audio \cite{kern2020audio}, mood-evoking colours \cite{huang2019influence} and lighting \cite{cornelio2022virtually}. Similar stimuli in virtual and physical worlds align user expectations, enhancing virtual experiences \cite{cipresso2018past}. Human factors, like perception, prior experiences and cognitive processes, influence how individuals interact with these experiences \cite{pizzolante2024virtual}, necessitating careful consideration of how expectations and experiences shape their perception of realism \cite{banos2000presence}. Users must feel part of the virtual world and interpret the experience as realistic for it to be believable and relevant. The method of achieving this varies by context. Virtual emergency training needs presence to evoke innate behaviours, while surgical training requires intricate realism.  

\subsection{Objectives}

The objectives of this study are then twofold:

\begin{itemize}
    \item To develop a novel mixed reality study approach enabling smooth interactions with physical products. 
    \item To investigate technical challenges in real-time data collection within mixed reality experiences.
\end{itemize}

Figure 2:	An immersed user’s view of the virtual questionnaire, positioned to the right in the virtual bar scene. 

Figure 3:	The three virtual contexts used in the study are: A) the neutral familiarisation/palate cleansing scene, B) the virtual sensory booth context and C) the virtual wine bar context.

\section{Methodology}

This study qualitatively explored an MR approach with 13 users to assess physical items in virtual contexts, specifically wine. This approach was later applied to quantitative product testing studies with 100 users, which are not included in this paper. An immersive application for VR HMDs facilitated product evaluations within a programmed sequence of virtual contexts. The Meta Quest 2’s passthrough camera capability was utilised to selectively embed contextually relevant monochrome camera footage of the users’ surroundings into their immersive experiences. Integrating gesture-responsive virtual questionnaires and custom glassware enabled concurrent immersed wine consumption and data collection. Virtual questionnaires were implemented, and qualitative feedback was collected to assess user experience. 

\subsection{Virtual Experience Design}

\subsubsection{Virtual Contexts}

\begin{figure}[h]
    \centering
    \includegraphics[width=\columnwidth]{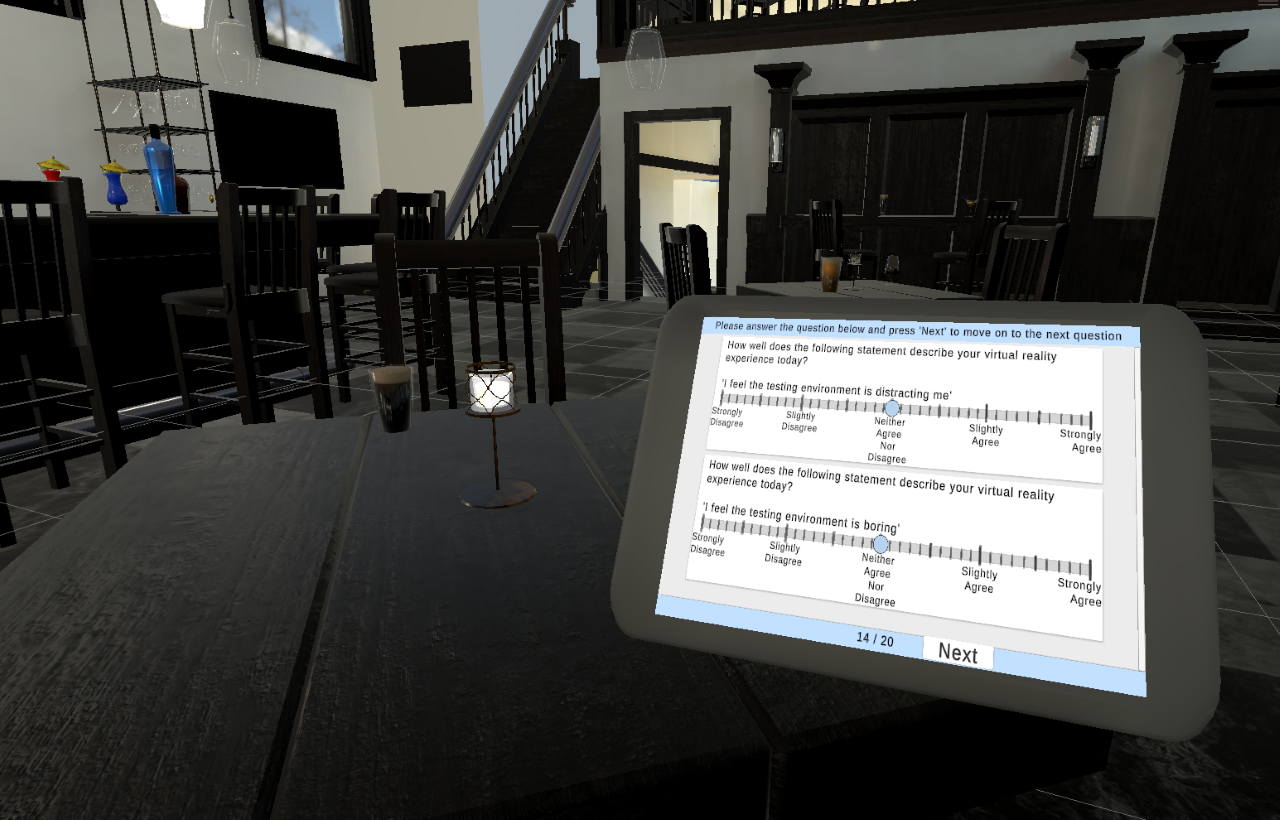}
    \caption{An immersed user’s view of the virtual questionnaire, positioned to the right in the virtual bar scene}
    \Description{An immersed user’s view of the virtual questionnaire, positioned to the right in the virtual bar scene}
    \label{fig:Questionnaire}
\end{figure}

\begin{figure}[h]
    \centering
    \includegraphics[width=\columnwidth]{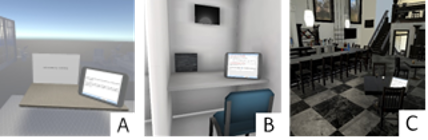}
    \caption{The three virtual contexts used in the study are: A) the neutral familiarisation/palate cleansing scene, B) the virtual sensory booth context and C) the virtual wine bar context.}
    \Description{The three virtual contexts used in the study are: A) the neutral familiarisation/palate cleansing scene, B) the virtual sensory booth context and C) the virtual wine bar context.}
    \label{fig:Scenes}
\end{figure}

Three virtual contexts were used in the study (figure 2): 
\begin{enumerate}
    \item a neutral environment
    \item a virtual sensory booth
    \item a virtual wine bar context
\end{enumerate}

The neutral environment facilitated familiarisation and palate cleansing (Figure 2. A), introducing immersion whilst reducing cognitive load \cite{meyer2019investigating}. This minimalist scene featured virtual furniture, including a virtual tablet on a white desk, which created a simple setting. The sensory booth VE replicated a standard sensory booth (Figure 2. B). The user’s field of view (FoV) overlooked the virtual tablet on the white desk, flanked by three white walls and other booths. A modern, minimalist virtual wine bar with high ceilings was designed to resemble a sophisticated city establishment, thereby enhancing recognition of familiar elements from real bars (Figure 2. C). Users could not teleport but could turn for a 360 degree view.  

\subsubsection{Mixed Reality Hand Interactions}
Live monochrome passthrough footage of the physical world surrounding the user was integrated into the virtual experience through designated areas aligned with their hands. When a user moved their hand(s) towards the left and into a pre-defined area, this MR hand feature activated. Users could then see their real hands (Figure 1. A), allowing interactions with the physical wine glass. Moving their hands to the right crossed an invisible threshold (Figure 1. B) built into the VE in front of their seated position, toggling the MR feature off and replacing the visibility of their physical hands (Figure 1. A) with virtual hands (Figure 1. C) via the Meta Quest 2’s hand-tracking feature. Users used a poking gesture (index finger outstretched) to interact with the virtual questionnaire interface, triggering buttons, activating checkboxes and dragging sliders. 

\subsubsection{Virtual Questionnaire}
Every scene included a virtual tablet located to the right of the user’s seated perspective, which was larger than a standard tablet to enable smoother interactions. This tablet functioned as a touch-screen device, utilising the Oculus Integration SDK’s functionality to accept poking gestures from either hand. The simplicity and intuitiveness of this interaction was designed to make it easy and natural for users to adopt, enabling the integration of various question formats, including multiple-choice, check-all-that-apply, and sliding scales. These questions were created using the Unity QuestionnaireToolkit asset and programmed to appear and disappear after set periods. In each context, the time left to complete a task was visible on a virtual countdown clock. Upon completing a scene, users could poke a virtual button to proceed, bypassing the timer.  

\subsection{Study Design}
The relevant institutional ethics committee granted ethical approval for this study. 

\subsubsection{Participants}
Thirteen wine drinkers (12 females, 1 male, Mean age = 40.6 years, SD age = 12.7) were recruited via local area advertisements. All users were wine drinkers of legal drinking age (18+). Ethics approval was granted, and disturbance allowances were provided. HMD spacers allowed spectacle wearers to participate.  

\subsubsection{Equipment}
Meta Quest 2 wireless HMDs were used unmodified. The virtual experience was created in Unity software using prefab objects from the Unity Asset Store, the Universal Render Pipeline and the balanced quality setting. High-resolution prefabs were decimated in Blender to reduce their polygon counts and avatars were created using the Ready Player Me platform and plugin. The virtual TV screen video montage was compiled using Adobe Premier Pro software.

\begin{figure}[h]
    \centering
    \includegraphics[width=\columnwidth]{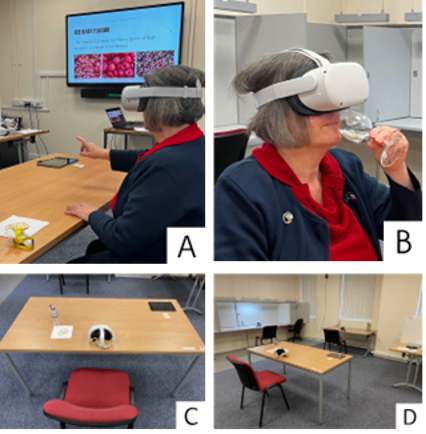}
    \caption{Photographs of the study setup: A) a user immersed in the experience using a pointed index finger hand gesture to register responses to the virtual questionnaire, B) a user drinking their wine sample from the custom glassware whilst immersed in the virtual experience, C) the desk setup for each user, providing a headset, palate cleansers and an iPad for the feedback questionnaire, and D) the room setup with multiple desk stations to allow up to 5 participants}
    \Description{Photographs of the study setup: A) a user immersed in the experience using a pointed index finger hand gesture to register responses to the virtual questionnaire, B) a user drinking their wine sample from the custom glassware whilst immersed in the virtual experience, C) the desk setup for each user, providing a headset, palate cleansers and an iPad for the feedback questionnaire, and D) the room setup with multiple desk stations to allow up to 5 participants}
    \label{fig:Participant}
\end{figure}

\begin{figure}[h]
    \centering
    \includegraphics[width=\columnwidth]{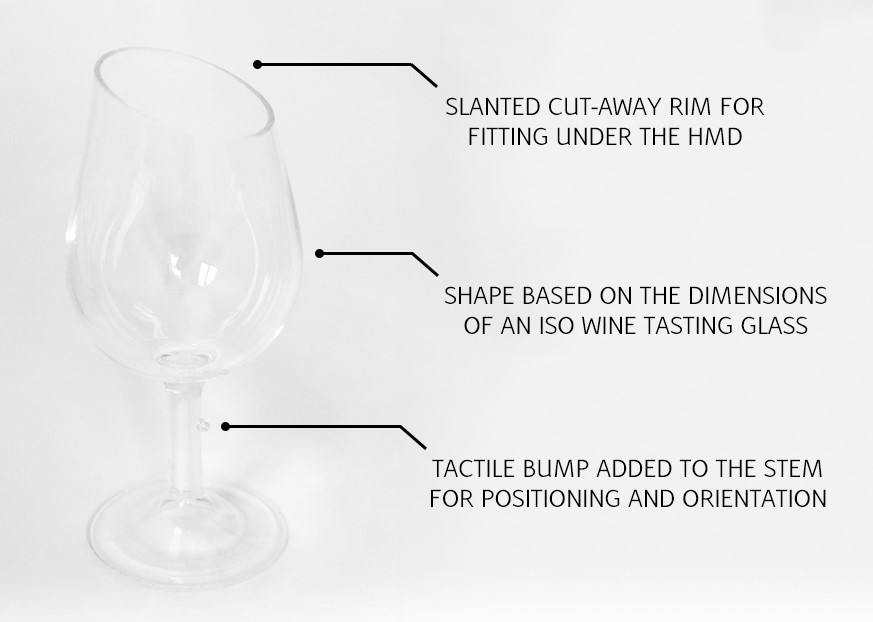}
    \caption{This study utilised a modified wine glass featuring a slanted rim designed to fit under an HMD, with a bump on the stem guide positioning and orientation.}
    \Description{This study utilised a modified wine glass featuring a slanted rim designed to fit under an HMD, with a bump on the stem guide positioning and orientation}
    \label{fig:Glass}
\end{figure}

To facilitate a seamless and authentic wine consumption experience, specially crafted wine glasses were produced (Figure 4) featuring a slanted cut-away edge designed to fit beneath HMDs. This innovative design enabled users to safely swirl their 40ml wine samples and tilt the glass to take sips while wearing the headset. Each stem had a small tactile bump to guide users to a specific, natural grasping point, minimising spillage risk and ensuring the longer edge was orientated to their lips. 

\subsubsection{Physical Space Setup}

Within the same physical room, adequately spaced desk and chair stations accommodated up to 5 simultaneously immersed users (Figure 5.D) who remained seated with headset guardian boundaries activated. Palate cleansing water bottles and crackers were positioned on the left of their desks. When users transitioned into a new virtual test environment, the facilitator placed a new wine sample in front of them. Once the experience concluded, participants removed their headsets and feedback was collected on the approach via an online questionnaire.  

\subsubsection{Procedure}

Before each session, the facilitator set up and calibrated the virtual experience on the headsets. Calibration involved placing both index fingertips on the physical table edge to capture their 3D coordinates for aligning the physical and virtual desks. The virtual experience consequently repositioned itself around the seated position. User codes and session details were entered using a virtual keyboard and pinch gestures to load the correct study steps. The headset remained on, allowing the user to wear it and press start.

All users attended three sessions across three visits, experiencing three different virtual contexts. Context order was randomised for each user. The first session began with a briefing on the VR setup. Once users were comfortable in the headsets, they remained continuously immersed. Training tasks in the neutral virtual environment familiarised them with immersion, encouraged interaction with physical objects and trained them to use hand gestures to respond to virtual questionnaires. The wine glasses initially contained water samples for users to practice drinking. Users were instructed by a programmed prompt to consume water and crackers to palate cleanse while wearing the headset, before being automatically transitioned into their first virtual test environment based on their randomisation plan. Guided by text prompts and a virtual countdown clock, they absorbed the ambience for 2 minutes and then answered questions on the virtual device. Each product evaluation took approximately 20 minutes to complete. Users then returned to the neutral scene for a palate cleanse before revisiting the same scene to evaluate the second wine. Open-response feedback was provided via an iPad after immersion. This procedure, excluding the familiarisation step, was repeated during the second and third sessions for two more test contexts.  

\subsubsection{Data Analysis}
After immersion, each user completed an open-response questionnaire evaluating functionality, to explore mixed reality hands and the ability to complete the task; practicality issues relating to user comfort;  feelings towards the experience, including immersion and environmental realism, and issues experienced and suggested improvements.

One coder conducted the thematic analysis \cite{clarke2017thematic} using NVivo software, ensuring a consistent approach to theme classification. This approach was selected for its ability to systematically identify, organise and offer insights into the themes and subthemes present in the dataset. Initial codes were generated, facilitating the identification, definition and naming of themes and subthemes. The virtual questionnaires validated the feasibility of collecting ordinal, nominal, and interval data using this novel method; the data itself is not presented here. This paper focuses on users’ feedback responses to understand transitions between digital and physical experimental elements.

\section{Results}

The analysis identified four key themes: practicality, functionality, experience and reflections on the design of the environments. Due to space restrictions, design is not covered in this paper. We also report the reflections and experiences of the sole facilitator. 

\subsection{Practicality – Usability of the Approach}

Reactions to the specialised wineglass and general comfort formed the practicality theme. Overall, feedback indicated that the wine glass facilitated a natural enjoyment of the wine. Users correctly located and orientated their wine glasses, resulting in no spillages or accidents. A user declared, “I found the glass easy to drink from, and I managed to find the glass without knocking it over”, whilst others found it to be “Easier than I thought - great to have the glass nodule to orientate the actual glass” and “the shape of the glass worked well with the headset”. The initial familiarisation phase helped users feel more confident while using the glasses in an immersive environment. Despite this, the facilitator observed some users were initially cautious in their first interactions and sips. One noted it was “A little tricky to consume, I felt I had to hold the headset on my head to allow me to drink properly. I located the glass easily enough but was tentative in my movements”. Tentative users consciously adjusted their interactions by taking “It gently” to lower the accident risk, with some taking a two-handed approach to feel more secure. Despite the modified glass design, some found it challenging to fit their wine glass under the HMD and take sips: “I was able to locate the glass easily and the locator bubble on the stem really helped…even though the glass is specially shaped I still felt I needed to hold my headset to allow me to tip of the glass without spilling the wine. You can feel some clonking of the glass touching the headset which is a reminder that it is not real”. Someone else found it “A bit clumsy but once I’d found the glass I kept hold of it so it wasn’t so odd”. Conversely, another user confidently “kept one hand for each (interacting with the glass and virtual questionnaire) as neither needed 2 hands for the task”. For some, unexpected triggering of the MR hand feature complicated their interactions with the wine glass, “Locating the wine was quite easy but I could find my virtual hand coming in even though I was using my left hand, which made it sometimes difficult to locate the glass”. One admitted breaking immersion to bypass the MR feature: “A bit tricky to find the reality bubble, must admit I cheated once and lifted my head so I could see out of the headset”. All users, however, quickly adapted and gained confidence as they interacted and sipped from the glass. As clarified by user feedback: “It took a few seconds to get used to it, after that it was all ok” and “Once I had figured out where the glass was, I found it easy to drink the wine. It did feel as though you were there”.  

Comfort was more inconsistent. Comfortable experiences enabled natural behaviours: “I felt very comfortable, loved the environment. Felt like I was having a nice glass of wine at the end of a busy day”. For a few individuals, over-tightening of the unpadded straps introduced discomfort, potentially reducing their immersion: “Just need to work on the comfort levels I think as an uncomfortable headset distracts from the experience and stops immersion”. With practice, each user’s ability to adjust their headset setup to their liking improved, dissipating comfort problems as the study progressed. The heavy weight of the headset became more pronounced the longer users were immersed. Combining this with the need to concentrate on reading and completing evaluation tasks caused some low-level dizziness and nausea for a couple of users: “I think sometimes reading the questions on the screen was hard and making me feel a bit dizzy”.  

\subsection{Functionality – Integration of MR Features}

The functionality theme incorporated calibration, the questionnaire and MR hands. Users reported interacting with physical objects was easiest when the physical and virtual worlds were well aligned. They felt reassured when they “Knew where the table was and everything was at the right height” as it enabled natural wine glass interactions, “After the adjustment, it’s quite precisely located and it’s easy to locate and reach the wine”.

Good calibration also facilitated smooth questionnaire interactions: “The questionnaire was easy to use and I soon got the hang of it”. Miscalibration and calibration drift sometimes caused the questionnaire's bottom edge to overlap with the tabletop, disrupting virtual interactions: “It was sometimes difficult to press the next button as it was very close to the desk” and “sometimes the sliding was not that easy” referring to the challenge of sliding the cursor along the line scale. Interestingly, some comments revealed how the act of responding to questions virtually impacted the focus of their attention. One user observed, “When I was doing the questionnaire, I noticed the sound much more than visual”, whilst another commented, “Especially when answering the questions, my focus was on reading the question instead of looking around the setting”. Feedback such as “It was fun to answer the questionnaire virtually” suggests positive engagement with this interaction method. 

Users reported issues managing and accounting for the switch between MR bubbles and their virtual hands. This functionality was further impaired by miscalibration and drift of the virtual environment’s anchoring to the physical space causing inappropriate activation of the MR zones, leading to varying levels of distraction, from “Some flashes of mixed reality in the scene but wasn’t too distracting” to “The reality bubble was distracting during the rest of the experience and flashing white”. The hand render sometimes intruded upon the passthrough footage when it should have deactivated: “I could find my virtual hand coming in even though I was using my left hand, which made it sometimes difficult to locate the glass”. Additionally, some users struggled to transition smoothly over the hand switch threshold. finding it “A bit disorientating” because “The mixed reality sometimes didn’t come up”. This difficulty could be compounded by a lack of familiarity and experience using the MR hand feature: “There was several moments that there was reality when it should be virtual, but I only need to move my head and hand around then it was fine”. For others, the feature was “Very handy and easy to understand”, ”Much easier than I thought it would be” and “Absolutely fine, it’s not something that I really noticed or focused on”. In summary, it could be “sometimes difficult but it worked most of the time”. Occasionally, these misalignments had a tangible impact on a user’s virtual interactions: “The hand gestures/action delays several times”. For others, the MR hands were a welcome distraction: “It was fine once I got the hang of it. It was quite distracting in an interesting way,” which aligned with facilitator observations that most users playfully moved their hands during acclimatisation to observe the MR feature. There was a learning curve for using it, but users found “You just have to adjust at a pace which is suitable for you”. Poor calibration could also hinder comfortable interactions with the virtual questionnaire and the wine glass. “Compared to where the desk and everything was, the answer screen was all too far round too my right so I had to really twist to the right to see the screen. This meant my wine was harder to locate as it felt far round to the left”. 

Overall, responses varied concerning activating and deactivating the MR hands feature for switching between finding physical consumables and interacting with the virtual questionnaire. Consistent calibration improved the reliability of the MR feature as users could find the appropriate modality of their hands readily “to hand”, whilst misalignments made physical and virtual interactions noticeably more difficult. Users with more experience in VR reported more favourable experiences, suggesting a familiarisation session is crucial for those with little prior exposure to this technology. Despite these challenges, all users drank from wine glasses while answering questions, ensuring full completion without data loss.

\subsection{Experience – Immersion and Realism}

The experience theme incorporated immersion and realism, with varying levels of immersion noted by users. When immersion and perceived realism were heightened, believability was elevated. For some, it felt as though they were present in a bar: “I was really immersed in the environment. The background music enhanced the ambience and gave the real feel of sitting in a bar”, indicating the importance of audio. Successful immersion evoked associations with memories of being in similar real-world scenarios, “Very immersed and reminiscent of the times I’ve been to wine bars”. Users who had never experienced immersive environments reported feeling fully immersed in the bar scene: “The virtual experience was very new to me. It was fun and engaging. I was totally immersed in the scene”. For others, discomfort prevented them from feeling truly immersed and reduced realism: “An uncomfortable headset distracts from the experience and stops immersion”.  

\subsection{Facilitator Observations}

A facilitator was present in the room with the immersed users to ensure the smooth operation of the study, resolving technical issues and distributing product samples when users were observed to have completed the palate cleanse steps. Users occasionally deviated from expected behaviour, requesting wine samples out of sync during training or ignoring prompts to palate cleanse between samples.

The initial immersion shifted study control to the user by necessitating direct interaction with the experience. This transition from reality to virtual reality required headset adjustments. The straightforward strap setup, along with training and accumulated experience from each session, ensured this task seldom required facilitator assistance and where needed, simple verbal guidance sufficed.  

When users put on the headsets, they were sometimes observed accidentally catching the buttons on the side as they adjusted the strap and positioning for comfort, altering the sound level or sending the headset into sleep mode. Additionally, the headset often recentred itself during this step, losing the pre-calibrated alignment established by the facilitator before the study started. On occasions where multiple users encountered these challenges at the same time, the start of their experience was sometimes delayed while they waited for assistance. Misalignments sometimes required multiple experience resets and recalibrations to rectify. Despite the disturbance encountered, users quickly gained confidence and adjusted to the setup, displaying a rapid learning trajectory as they more assertively and efficiently progressed through the experience. 

Glass interactions varied between users. Most were witnessed gripping around the bump on the glass's stem, following the given instructions. Others clasped the glass bowl, showing confidence in their ability to see and handle the glass using the passthrough feature. However, user interactions with physical items became noticeably more confident and efficient as sessions progressed. People reclined in their seats into more relaxed postures, holding their wineglasses with one hand, rather than two. Some individuals who originally kept physical contact with the glass to avoid misplacing it either relaxed their grip or released it entirely. Meanwhile, individuals who frequently adjusted their headset position became more proficient at initially setting it up for improved comfort and clarity. One user was initially observed lifting the headset off the bridge of their nose with one hand while raising the glass with their other hand. However, they resolved this issue without assistance by tightening their headset straps. All users demonstrated task comprehension by the end of the first session, with subsequent sessions reflecting incremental gains in confidence through more assured behaviour. 

The thresholds for activating the passthrough footage or tracked hands were invisible to the user. Consequently, users were often observed waving their hands around in front of them, sometimes smiling and playing with the novelty of the feature to see their hands switch. Conversely, participants were sometimes observed making larger, more purposeful hand movements. This confirmed the users’ reports of trying to “find” a particular presentation of their hands and adopting this behaviour to try to force a switch between their virtual and real hands when the incorrect one was activated.

\section{Discussion}

This study assessed the potential and limitations of this novel approach. We now present insights for refining and optimising the approach and lessons for others pursuing similar methods. 

\subsection{Action-Oriented Mixed-Reality Realism}

Previous research has explored varying the visual realism of individual elements in virtual contexts, such as simulated food [25], alongside tracking food objects in VR [26] and various contrivances for allowing users to consume while immersed [33]. This study aimed to enable seamless, interchangeable, natural interactions between digital and physical objects, incorporating action-oriented realism alongside aesthetic likeness. Switching between physical and digital elements in MR experiences requires a unique design approach. When elements are too close together, they can disrupt smooth transitions. Users may struggle to distinguish between them, resulting in interaction issues and obscured content. Moreover, frequent focus shifts can increase cognitive load, causing disorientation and task performance fatigue. A solution to these challenges could be to delegate the transition process to users. For instance, a virtual button could toggle real-world visibility as needed, but it would remind users they were navigating between two worlds, reducing immersion. Various temporal models could also be implemented, initiating switches based on timings, sequence orders or phase durations. For instance, a user’s progress, elapsed time, or prescheduled timepoints could be used. Furthermore, task-aware models could show virtual content following a physical object interaction. For example, sipping wine could trigger the next virtual question to be revealed, providing a deeper level of integration and preserving physical affordance fidelity. Alternatively, contextual models could use visuals, audio, sounds, haptics, proximity or gaze detection to guide transitions. Unique visual styles, including colours and glowing or pulsing effects, could help distinguish between virtual and real objects, as could emphasising threshold and zone boundary positions. Similarly, reducing distractions from the physical world could aid differentiation whilst sounds and haptic feedback could verify that transitions have occurred, enhancing user trust. 

This study required users to focus more on the virtual background content than typical AVP experiences, requiring a more subtle and selective integration of real-world elements. The choice to use fixed distance thresholds, requiring activation via physical movements, was driven by headset capabilities. We strategically attached MR passthrough zones to the wrists to localise visibility to the hands holding the glass or water bottle, but these zones could be fixed in static positions if more obvious, continuous visibility was required. Other research has incorporated passthrough visibility of entire tabletops to present complete meal setups [35], facilitating easy tracking and safe interactions with heterogeneous objects. However, their visual intrusion can also divert attention from the virtual content, potentially reducing presence and immersion. Our approach aligned with previous research that found users prefer more virtual content than real in MR experiences [73]. The passthrough, rendered in greyscale and tinted to blend better with the virtual lighting, allowed users to maintain awareness and have a clear view of their wine while consuming it.  

Integrating specialised tools into VEs for interactions with physical objects depends on hardware capabilities and practical design experience. More sophisticated MR headsets can use LiDAR to map environments spatially, tracking user movements and proximity to mapped physical objects. Meanwhile, sensors detecting shapes can be paired with Computer Vision methods, such as image recognition and marker tracking, to facilitate smooth transitions between real and virtual environments. Privacy restrictions, however, can limit access to the required HMD camera footage. 

Accurate and reliable synchronisation between the realms improves user experiences by minimising disorientation and facilitating smoother transitions. Therefore, our goal was to create interfaces that are both responsive and intuitive by aligning expected, natural, and desired movements. Feedback on user interaction trajectories highlighted aspects of the immersive experience where users' natural interactions fell short of the system's expectations or requirements. Most of these issues centred on misalignments, with improved calibration reliability emerging as a key factor for increasing user confidence, alleviating blind spot fears and minimising accident risks. The placement of a user’s hands when the experience loaded, relative to the MR feature’s invisible 3D activation zone, may have occasionally resulted in the passthrough visibility being erroneously activated, triggering the flashes of reality mentioned in some feedback. Visibly demarking the edges of the zone would be a practical solution, but their inclusion would be incongruous with real-life scenarios, thereby reducing realism. Alternatively, repositioning the activation zone boundaries could help resolve this issue. Additionally, users may be required to position their hands in a specified area, away from the zone, at the start of the experience.  

The nuances of how people interact with physical objects must be accommodated as much as possible within virtual worlds to achieve true realism. Previous immersive wine research has been hindered by the inability to use conventional glassware with HMDs. Consequently, this study designed ergonomically comfortable wine glasses to enable sequences of natural interactions. The glass prototype allowed everyone to sip their wine whilst surveying their virtual surroundings and providing responses. Users could pass the glass between their hands and hold it however they wished and felt most comfortable. This novel design approach provides new opportunities to explore wine consumption habits and interactions within immersive experiences. The addition of the tactile reference point on the glass stem, to guide correct glass orientation, was appreciated by users. Good design is an iterative process, modifying prototypes based on feedback. User responses indicated that further refinement of the glass’s slanted edge angle and positioning could reduce headset clinking and decrease the level of head tilt required for the final sip. This highlights the need to consider how immersed users perceive the size and orientation of physical objects obscured in the virtual world. Accessible user design principles can help inform the adaptation of physical objects to enhance accessibility. The MR feature allows various consumables and food-related objects to enter the virtual world. Consequently, this new experimental approach has considerable potential beyond wine tasting if a more comprehensive range of VR-adapted glassware (e.g., beer tankards, gin glasses and latte glasses) were to be developed. Similarly, custom-shaped crockery and utensils made from standard materials and mimicking standard designs, wherever possible, would help maintain authenticity. Alternatively, 3D-printed items could meet more complicated immersive study needs. Redesigning food equipment this way could help physical products transition into the virtual world, allowing for more natural consumption interactions to be simulated.  

Although the digital design world is ever-expanding, creative and adaptable physical design solutions will always be required to enable human connections when blended environments are encountered [74]. The interplay between physical and digital design elements in MR experiences could help enhance immersed user interactions with human facilitators. Alternatively, given that users may be physically present in the same location yet engaged in distinct experiences, future setups could incorporate an avatar-embodied facilitator within the VE. Conversational user interfaces could collect verbal responses, while cameras monitor and record interactions [76].  

The study aimed to replicate established methods for collecting user data through a tablet device interface in the VE. Enabling virtual data responses via virtual interfaces, while observing reality and drinking real wine, was a complex endeavour. Humans interact with physical objects through direct sensory and bodily engagement. Using controllers would have added an unnatural layer of separation, felt out of place in the virtual contexts and required additional training to use effectively. By simplifying the questionnaire interactions to require only one type of hand gesture, each user’s requirement to learn relevant skills was reduced, making the experience more accessible. Open-response questions, however, could not be gathered as easily and efficiently in this way. Since this study, advancements in virtual keyboards now allow for touch-typed responses without the need for pinch gestures, enhancing the accessibility of immersed open-response capture. However, typing out lengthy responses takes time, and with time comes the risk of increased discomfort from wearing the headset for extended periods. Like other methods for capturing open responses, immersed users may tend to provide brief responses and omit valuable insights in the interest of progressing promptly. 

\subsection{Designing End-to-End Immersive Studies}

This study demonstrates the feasibility of conducting complex immersive studies in situ, involving physical product evaluations inside HMDs, through a relatively straightforward approach controlled by the user rather than the facilitator. 

The facilitator had no visibility of each immersed user’s view but needed to deliver and collect wine samples at specific points in the experience. Consequently, headset audio changes and user gestures were monitored to track their progress and identify when facilitator interventions were needed. There was a risk that these key moments could be delayed or missed if the facilitator was preoccupied supporting others in the room. Similarly, if a participant did not follow the virtual prompts as expected, misconstrued cues could incorrectly trigger the facilitator into action. For instance, if a user ignored the virtual prompt to drink some water, the facilitator would not observe their cue to deliver the next sample. Subsequently, tools need to be developed to give facilitators more access to immersive experiences. Seeing each user’s immersed point of view (PoV) would convey their progress wordlessly, highlighting issues promptly and reliably. One headset’s PoV can be cast to a device for real-time monitoring, but studies involving multiple headsets casting concurrently would require specialist software to handle and present these feeds simultaneously. Similarly, if the facilitator could remotely take charge of the experience, allowing them to restart the program or calibration process, it would prevent disruptive physical and verbal interruptions, helping maintain user immersion. 

Some physical items require preparation for immersive interactions. The quantity and temperature of the test products may need to be tightly controlled, influencing how and when they are prepared. Our wine samples required refrigeration, pre-pouring into glasses and presentation to users at specific moments to ensure they experienced the correct wine-context pairings. To achieve authenticity, users should ideally open wine bottles and pour their samples into glasses when prompted by the experience. However, this creates logistical challenges since the passthrough visibility bubble would have to be significantly larger to accommodate a full wine bottle, which could disrupt the immersive experience. Furthermore, consistently serving exact sample sizes whilst immersed is challenging and lacks accuracy and consistency without a facilitator’s involvement. As an alcoholic product, the sample size must be stringently restricted. Individually presented pre-packaged samples, such as a single serving in a mini bottle, could mitigate these issues whilst maintaining authenticity. Nonetheless, experiments often require the inclusion of multiple items, and single-portion samples may be impractical. This issue could be alleviated by using passthrough to provide visibility of a full tabletop, facilitating easier item access and selection, thereby simplifying more complex immersed interactions. Since challenges vary across items, resolutions must be handled individually. 

Users navigated the virtual environments via interactive interfaces, progressing at their own pace or being time-restricted according to the study protocol. Timers were integrated into each phase of the experience, establishing a time limit to ensure users completed within a suitable timeframe. They could proceed immediately if they finished their questionnaires early, but other elements, such as acclimatisation, were fixed and unskippable. This ability to accommodate individual preferences while still preserving experimental control makes immersive approaches highly versatile and useful for various applications. The facilitator's verbal introduction, followed by a video, eased the initial shift from reality to virtual reality by visually preparing users for the immersive experience. Having noticed how quickly users adapt to this study’s approach, we suggest integrating these briefings into the virtual environment to enhance the immersive experience. Calibration guidance, however, would always need to be conveyed before immersion. First-time users appreciate the reassurance of having someone physically present in the room to assist with any technical problems, but this need diminishes with experience. Familiarising users with immersion and immersive interactions via an initial training step is essential, enabling effective navigation in virtual worlds while also enhancing comfort, confidence, and engagement [58, 60]. Otherwise, they may struggle to adjust to the headset and become distracted during the experiment, which can lead to the technology evoking a novelty effect. The stimulation and excitement of a new experience can heighten a user’s attention and impact their interactions, potentially skewing data collected during immersive experiments, particularly initial data [61]. Encountering something new and unfamiliar can increase cognitive load, resulting in unforeseen interactions with the virtual environment [62]. Once familiarised, users can be rotated through randomised sequences of test conditions enabling the testing of various virtual contexts and physical item pairings. 

While some users occasionally found this setup awkward or cumbersome, it did collect full datasets from all users. While home studies do offer benefits for collecting data in real-life settings, VEs can create an immersive atmosphere that fosters natural interactions alongside structured facilitation. This capability could enable immersive studies to occur asynchronously, remotely, or on a larger scale.

\section{Limitations}

This pilot study provided qualitative insights into functionality, practicality and user experience, however our sample was limited to 13 users. The cohort was drawn from the general population, but primarily included females of mixed ages, potentially limiting feedback themes. The Meta Quest 2 headsets were selected for their price, all-in-one design and widespread availability. However, their entry-level setup inherently limited graphic fidelity, while their chunky design, heaviness and unpadded straps made them less comfortable to wear than other headsets. Additionally, MR passthrough video was limited to less realistic monochrome, unlike the full-colour footage offered by newer headsets. While now superseded by the Meta Quest 3 and the availability of colour passthrough, we argue that the challenges highlighted by the study and our implementation remain relevant, if not exaggerated, in more recent devices. 

\section{Conclusion}

We have presented a novel immersive approach for integrating physical and digital elements within VEs. A programmed experience was developed to hand over study control primarily to the user and reduce facilitator input. This setup enabled unobstructed immersed object interactions in predetermined sequences of VEs. Combining mixed reality with redesigned physical glassware allowed for direct object observations, going beyond simulated likeness. Previous efforts to simulate genuine interactions with physical objects in virtual settings encountered numerous practical constraints affecting data accuracy and constraining research opportunities. Our work has made substantial progress in addressing these challenges, providing a foundation for future studies to build upon in this domain. Programmed prompts ensured continuous immersion with timely completion and minimal facilitator involvement. Affordable HMDs improved study efficiency by allowing simultaneous data collection from multiple users in the same physical space. An MR transitioning hand feature facilitated simultaneous interactions with physical and virtual items, improving realism and maintaining immersion. Selective passthrough enabled comfortable drinking from custom-designed wine glasses while wearing HMDs. Virtual questionnaires were integrated to gather immediate feedback through simple gestures requiring minimal training. Feedback indicated that this approach successfully facilitated immersive product assessments, but further refinement is needed to enhance realism, reliability, and comfort. Furthermore, there is a need for tools that allow facilitators to track the in-headset progress users and to be able to intervene in the virtual aspects of these studies remotely. Our approach effectively integrated virtual and physical interactions while gathering real-time data and facilitating multi-user testing.

\bibliographystyle{ACM-Reference-Format}
\bibliography{article}

\appendix
\end{document}